%% file: tractor_trailer_adaptive_blue.tex
\RequirePackage[T1]{fontenc}
\documentclass[letterpaper, 10 pt, conference]{ieeeconf}  %

\IEEEoverridecommandlockouts                              %

 \usepackage{mathrsfs}
 \usepackage{xcolor}
  \usepackage{mathtools}

\usepackage{amsmath,amssymb,amsfonts}
\usepackage{graphicx}
\usepackage{algorithm,algorithmic}

\usepackage{textcomp}

\usepackage{setspace}
\usepackage{lipsum}

\usepackage{mathtools}
\usepackage{enumerate}

\usepackage{caption}
\usepackage{subcaption}
\usepackage{algorithm}
\usepackage{float}

\newtheorem{theorem}{Theorem}

\newtheorem{lemma}{Lemma}

\newtheorem{remark}{Remark}

\usepackage{hyperref}

\makeatletter
\let\NAT@parse\undefined
\makeatother
\usepackage{cite}

\newtheorem{innerexample}{Example}

    {\begin{innerexample}[#1]\pushQED{\qed}}%
    {\popQED\end{innerexample}}
\allowdisplaybreaks

\title{\LARGE \bf
Adaptive Control of a Unicycle Tractor-Trailer with Unknown Hitch Length in Polar Coordinates
}
\author{Velimir Todorovski, Yebin Wang, and Miroslav Krsti\'{c} %
\thanks{
}
\thanks{V. Todorovski and M. Krstic are with the Department of Mechanical and Aerospace Engineering, UC San Diego, 9500 Gilman Drive, La Jolla, CA, 92093-0411, USA. Email: {\tt\small \{vtodorovski,mkrstic\}@ucsd.edu} This work was done while V. Todorovski was a research intern at Mitsubishi Electric Research Laboratories (MERL), Cambridge, MA 02139, USA. }
\thanks{Y. Wang is with MERL. Email: \tt{yebinwang@merl.com}.}
}

\usepackage{tikz}
\usetikzlibrary{arrows.meta,calc}
\hypersetup{hidelinks}
\begin{document}
\raggedbottom

\maketitle
\thispagestyle{empty}
\pagestyle{empty}

\begin{abstract}
In a companion paper, we design control laws that establish exponential stabilization
of a unicycle tractor-trailer with known hitch length. Here, we sacrifice
the exponential convergence guarantee to handle an unknown hitch length.
The controller uses adaptive backstepping with tuning functions in
range-normalized polar coordinates. A single parameter estimate
compensates for the unknown length in both the trailer heading and
relative heading dynamics. An exponential parameterization preserves
positivity of the length estimate. For every non-jackknifed initial
configuration at nonzero distance from the target, a composite Lyapunov
function establishes asymptotic convergence of the normalized parking
errors and avoidance of jackknifing. These guarantees require neither
known length bounds nor exact identification of the hitch length. The proposed design is validated via simulation.
\end{abstract}

\section{Introduction}

We develop adaptive feedback laws for parking a kinematic tractor-trailer,
where the tractor is a unicycle and the hitch-length is an unknown. A motivating application is a warehouse in which one tractor is
used with interchangeable trailers of different hitch lengths. In this
setting, a controller that requires the exact length must be reconfigured
when the trailer changes. Our objective is a single adaptive design that
uses measured trailer position and an online parameter estimate for each
parking maneuver. The hitch length is assumed constant during a maneuver.

The focus on feedback stabilization distinguishes the present work from approaches to trajectory tracking, path following, and motion planning~\cite{yang2025review,li2019tractor,tilbury1995trajectory,ljungqvist2019path,ma2025hierarchical,rouchon1993flatness,altafini2001feedback,astolfi2004}. In particular, stabilization to a set point is a fundamentally different control problem for nonholonomic vehicles~\cite{jiang2010controlling}, where nonholonomic kinematics impose topological
restrictions on feedback design. The necessary conditions of Brockett, Ryan,
Coron, and Rosier constrain asymptotic stabilization by time-invariant
feedback in Cartesian coordinates~\cite{brockett1983asymptotic,ryan1994brockett,coron1994relation}.

\begin{figure}[t]
\centering
\input{adaptive_geometry.tex}
\captionsetup{labelfont={color=black},textfont={color=black}}
\caption{Trailer-centered parking geometry. The trailer axle center is
$(x,y)$, the headings are $\xi$ and $\theta$, and the hitch length is $d$.
The range $\rho$ and polar angle $\delta$ are measured from the trailer
to the target. The lighter configuration illustrates the desired alignment.}
\label{fig:tt_cord}
\end{figure}
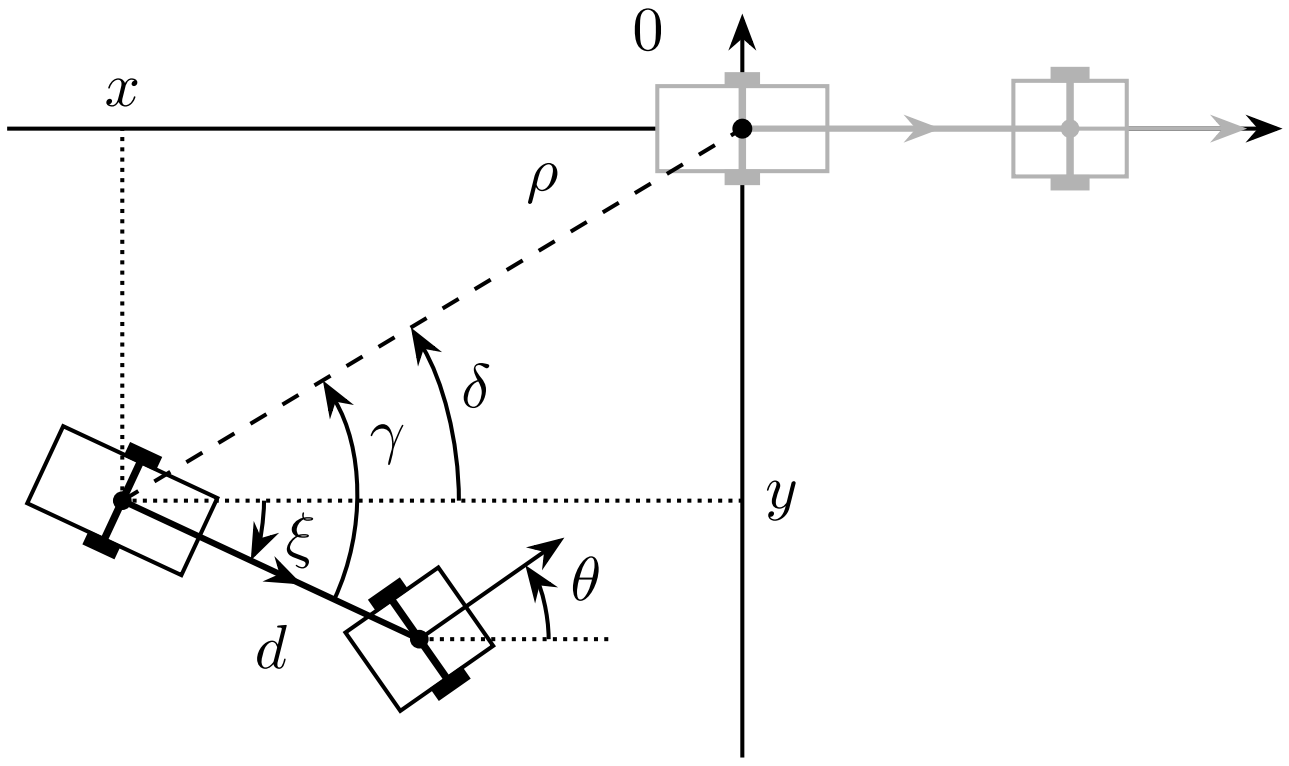

Existing tractor-trailer methods circumvent these obstructions using time-varying feedback~\cite{sordalen1993conversion,sordalen1993exponential,lizarraga2001approximation,vendittelli2000stabilization}. These methods produce undesirable oscillatory trajectories when maneuvering in confined spaces.
Combining time-varying stabilization of the unicycle with a separate stage for aligning the trailer with the tractor also been proposed~\cite{khalaji2016stabilization}, with no guarantees on the stabilization of the full configuration.
Other alternatives include vector field orientation and transverse function control, which provide only practical stabilization in Cartesian coordinates and can leave the trailers misaligned~\cite{michalek2012vfo,pazderski2012transverse}, while tighter error bounds in the latter require highly oscillatory control inputs.

This work builds on recent breakthroughs in the stabilization of unicycles, bicycles, and 3D nonholonomic vehicles~\cite{todorovski2026nonholonomicrobotparkingfeedback,kim2025nonholonomicrobotparkingfeedback,todorovski2026global}, where polar coordinates are used to bypass Brockett's obstruction by exploiting their inherent singularity at the origin.
Here, we extend the backstepping designs in our
companion paper~\cite{todorovski2027global} to achieve parking
with an unknown hitch length. The adaptive design establishes
asymptotic convergence without requiring known length bounds
or exact parameter identification.

We achieve this through a novel adaptive
backstepping design based directly on the trailer-centered model.
The reciprocal of the unknown hitch length multiplies the longitudinal
input in both the trailer heading and relative heading dynamics.
In the backstepping construction, this uncertainty appears in the gain
of the virtual steering input and also in the dynamics governing that
input.
Since the unknown hitch length is positive, the uncertain gain has
known sign but unknown magnitude. We use an exponential
reparameterization that preserves positivity of the length estimate
and avoids singularities caused by an estimate crossing zero.
We design a single adaptive parameter estimate that compensates
for the unknown hitch length in both dynamics, with an update law
constructed using the tuning functions
approach~\cite{krstic1995nonlinear}.

To the best of our knowledge, this combination of exponential
reparameterization and adaptive backstepping using tuning functions
to compensate for an unknown positive parameter shared by the
virtual control gain and the dynamics of the virtual input has not
previously been explored in the adaptive control literature.

The resulting Lyapunov analysis
establishes dissipation in the normalized parking variables without
requiring the true hitch length in the implemented feedback.

The design applies globally on the admissible polar domain, requiring
a nonzero initial distance to the target and a non-jackknifed initial
configuration. The feedback intrinsically prevents jackknifing
throughout the maneuver, as ensured by the Lyapunov analysis.

\section{A primer on adaptive control with unknown but positive control directions}
\label{sec:adaptive_primer}
Consider the scalar system
\begin{equation}
    \dot x=x+\vartheta u,\qquad \vartheta>0,
    \label{eq:primer_plant}
\end{equation}
where $\vartheta$ is an unknown positive constant.
A direct certainty-equivalence approach would estimate $\vartheta$ by
$\hat\vartheta$ and the controller $u=-x/\hat\vartheta$ to cancel the unknown uncertainty.
However, an unconstrained update need not preserve $\hat\vartheta>0$,
and the resulting closed-loop differential equation is undefined at
$\hat\vartheta=0$.
To preserve positivity, write $\vartheta=e^{-b}$, with unknown $b\in\mathbb R$,
and let $\hat b$ estimate $b$. Then $\hat\vartheta=e^{-\hat b}>0$
for every finite $\hat b$.
The weighted dynamics $e^b\dot x=e^b x+u$ shift the uncertainty from
the input coefficient to the unstable drift.
This motivates the control law
\begin{equation}
    u=-x-e^{\hat b}x,
    \label{eq:primer_controller}
\end{equation}
where $-e^{\hat b}x$ compensates for the estimated drift and $-x$
provides damping.
To determine the update law, define the estimation error
$\tilde b=b-\hat b$ and consider
\begin{equation}
    V_{\rm s}
    =\frac{e^b}{2}x^2+e^{\tilde b}-\tilde b-1.
    \label{eq:primer_lyapunov}
\end{equation}
Using \eqref{eq:primer_plant}, \eqref{eq:primer_controller}, and
$\dot{\tilde b}=-\dot{\hat b}$ gives
\begin{align}
    \dot V_{\rm s}
    &=-x^2+(e^b-e^{\hat b})x^2
      -(e^{\tilde b}-1)\dot{\hat b}
      \nonumber\\
    &=-x^2+(e^{\tilde b}-1)
      \left(e^{\hat b}x^2-\dot{\hat b}\right).
    \label{eq:primer_derivative_before_update}
\end{align}
Choosing
\begin{equation}
    \dot{\hat b}=e^{\hat b}x^2
    \label{eq:primer_update}
\end{equation}
therefore cancels the estimation-error term and yields
\begin{equation}
    \dot V_{\rm s}=-x^2\leq0.
    \label{eq:primer_dissipation}
\end{equation}
Since $\dot V_{\rm s}=0$ only when $x=0$, LaSalle's
invariance principle gives $x(t)\to0$.
The same exponential parameter-error term will be used in the
tractor-trailer design below.

\section{Cartesian and Polar Tractor-Trailer Models}
We start from the kinematic model expressed at the trailer axle center,
\begin{subequations}
\label{eq:sordalen_tractor_trailer}
\begin{align}
    \dot{x}&= v \cos(\theta-\xi)\cos\xi \,, \\
    \dot{y} &= v \cos(\theta-\xi)\sin\xi \,, \\
    \dot{\xi} &= \frac{v}{d}\sin(\theta-\xi) \,, \\
    \dot{\theta} &= \omega \,,
\end{align}
\end{subequations}
where $(x,y)$ is the trailer position, $\xi$ is the trailer heading, $\theta$
is the tractor heading, and $v$ and $\omega$ are the tractor's longitudinal
and angular velocities. The hitch length $d>0$ is constant and unknown.

\begin{table}[t]
\renewcommand\arraystretch{1.3}
\centering
\begin{tabular}{|l|l|l|}
\hline
\textbf{Polar Coordinates}  & \textbf{Description} \\
\hline
$\rho = \sqrt{x^2 +
y^2}$  & Distance to origin \\
\hline
$\delta = \text{{\rm atan2}}(y ,x )  + \pi$ & Polar  angle
\\
\hline
$\gamma = \delta - \xi$  & Line-of-sight (LoS) angle   \\
\hline
$\varphi = \tan(\theta - \xi)$  &No jackknifing rel. heading\\
\hline
\end{tabular}
\caption{Polar coordinates and their expressions in terms of Cartesian coordinates from the trailer's perspective.
}
\label{tab:polar_coordinates}
\end{table}
Then, the system \eqref{eq:sordalen_tractor_trailer} in polar coordinates is
\begin{subequations}
\label{eq:polar_tractor_trailer}
\begin{align}
\dot{\rho}
&=
-\frac{v}{\sqrt{1+\varphi^2}}\cos\gamma,
\\
\dot{\delta}
&=
\frac{v}{\rho\sqrt{1+\varphi^2}}\sin\gamma,
\\
\dot{\gamma}
&=
\frac{v}{\sqrt{1+\varphi^2}}
\left(
\frac{\sin\gamma}{\rho}
-\frac{\varphi}{d}
\right),
\\
\dot{\varphi}
&=
(1+\varphi^2)\omega
-\frac{v}{d}\varphi\sqrt{1+\varphi^2}\,,
\end{align}
\end{subequations}
where the corresponding definitions of the polar coordinates are provided in Table~\ref{tab:polar_coordinates}. The Cartesian and polar coordinates can be visualized in Fig.~\ref{fig:tt_cord}.
To prevent jackknifing, the relative tractor-trailer angle, denoted by $\theta-\xi$, must remain in $(-\pi/2,\pi/2)$. %
This constraint is encoded through the coordinate $\varphi=\tan(\theta-\xi)$ and boundedness of $\varphi$. %

Since the polar coordinates are only valid on the set $\{\rho > 0\}$ and  $\varphi \in \mathbb R$, we introduce the state space
\begin{align}
\mathcal{S} := \left\{ \rho > 0 \right\} \times \mathbb{R}^3,
\label{eq:ss_S}
\end{align}
on which the states $(\rho,\delta,\gamma,\varphi) \in \mathcal{S}$ evolve
and for each $(\rho,\zeta_1,\zeta_2,\zeta_3) \in \mathcal{S}$, we define the norm
\begin{align}
|(\rho,\zeta)|_{\mathcal{S}}
:= \rho + |\zeta_1| + |\zeta_2| + |\zeta_3|.
\label{eq:metric_S}
\end{align}
In Cartesian coordinates, the Brockett--Ryan--Coron--Rosier necessary conditions rule out continuous time-invariant stabilizers for the tractor-trailer model \eqref{eq:sordalen_tractor_trailer}. In the polar coordinates (cf. Tab.~\ref{tab:polar_coordinates}), these conditions do not apply, since these coordinates are only defined on $\{\rho>0\}$ and \eqref{eq:polar_tractor_trailer} has a singularity at $\rho=0$. Thus, the polar transformation removes this particular obstruction, but by itself does not imply the existence of a smooth static stabilizer.

\section{Adaptive Backstepping Through Polar and Range-Normalized Coordinates}
\label{sec:adaptive_coordinates}
In this section, we first normalize the angular coordinates and choose a
longitudinal velocity for our backstepping design. We then exponentially reparameterize the unknown hitch-length,
retaining its effect in the physical relative-heading dynamics for the
adaptive steering design.

\subsection{Parking geometry via range-normalized coordinates}

The LoS angle $\gamma=\delta-\xi$ is measured relative to the trailer heading.
It can change only when the tractor moves. During the approach towards the target, alignment
with the desired orientation can be encoded through the range-normalized
angles
$\bar\delta = \frac{\delta}{\rho}, \bar\gamma = \frac{\gamma}{\rho}.$
Keeping these variables bounded ensures that $\delta$ and $\gamma$ vanish
at least as fast as $\rho$, and hence that $\xi \to 0$, at least as fast as $\rho \to 0$. Since $\rho>0$ on $\mathcal S$, the normalization is well defined.
Applying it to \eqref{eq:polar_tractor_trailer} gives
\begin{subequations}
\label{eq:good_for_backstepping}
\begin{align}
\dot\rho
&=-\frac{v}{\sqrt{1+\varphi^2}}\cos(\rho\bar\gamma),\\
\dot{\bar\delta}
&=\frac{v}{\rho\sqrt{1+\varphi^2}}
\left[\bar\gamma\operatorname{sinc}(\rho\bar\gamma)
+\bar\delta\cos(\rho\bar\gamma)\right],\\
\dot{\bar\gamma}
&=\frac{v}{\rho\sqrt{1+\varphi^2}}
\left[\bar\gamma\operatorname{sinc}(\rho\bar\gamma)
+\bar\gamma\cos(\rho\bar\gamma)-\frac{\varphi}{d}\right],\\
\dot\varphi
&=(1+\varphi^2)\omega-\frac{v}{d}\varphi\sqrt{1+\varphi^2}.
\end{align}
\end{subequations}
where $\operatorname{sinc}(s)=\sin(s)/s$ for $s\ne0$
and $\operatorname{sinc}(0)=1$.
The LoS angle $\gamma = \rho\bar\gamma$ enters the
$(\rho,\bar\delta)$-subsystem through sine and cosine nonlinearities. This
nonaffine dependence motivates the unconventional backstepping construction
used in the earlier unicycle and bicycle
designs~\cite{todorovski2026nonholonomicrobotparkingfeedback,kim2025nonholonomicrobotparkingfeedback,todorovski2026global}.

\subsection{From parking geometry to control design}

To express the trigonometric terms in
\eqref{eq:good_for_backstepping} in a form suitable for our
backstepping design, we introduce the following bounded functions
\begin{align}
\psi_1(r,s)
&= \frac{\cos(r-s)-\cos(s)}{r},
\label{eq:psi_1_definition}\\
\psi_2(r,s)
&= \frac{\partial\psi_1(r,s)}{\partial s}
= \frac{\sin(r-s)+\sin(s)}{r}.
\label{eq:psi_2_definition}
\end{align}
At $r=0$, we define $\psi_1(0,s)=\sin s$ and
$\psi_2(0,s)=\cos s$ by taking the limits as $r\to0$.
With these definitions, both functions are $C^\infty$
in $(r,s)$ and satisfy $|\psi_1(r,s)|\le1$ and
$|\psi_2(r,s)|\le1$ for all $(r,s)\in\mathbb{R}^2$.
In particular, $\psi_1(0,0)=0$ and $\psi_2(0,0)=1$.
These values also hold at $(0,2n\pi)$, so that
$\psi_1(0,2n\pi)=0$ and $\psi_2(0,2n\pi)=1$
for all $n\in\mathbb{Z}$.
With \eqref{eq:psi_1_definition} and \eqref{eq:psi_2_definition}, system \eqref{eq:good_for_backstepping} is rewritten as
\allowdisplaybreaks
\begin{subequations}
\label{eq:rewritten_normalized_polar_sordalen}
\begin{align}
\dot\rho
&=\frac{v}{\sqrt{1+\varphi^2}}
\Bigl[-\cos\bigl(\rho(\bar z-\bar\gamma)\bigr)
+\rho\bar z\,\psi_1(\rho\bar z,\gamma)\Bigr],
\\
\dot{\bar\delta}
&=\frac{v}{\rho\sqrt{1+\varphi^2}}
\Bigl[-\frac{\sin\bigl(\rho(\bar z-\bar\gamma)\bigr)}{\rho} +\bar\delta\cos\bigl(\rho(\bar z-\bar\gamma)\bigr)
\nonumber\\
&\qquad \qquad \qquad
+\bar z\,\psi_2(\rho\bar z,\gamma)
-\rho\bar\delta\bar z\,\psi_1(\rho\bar z,\gamma)\Bigr],
\\
\dot{\bar\gamma}
&=\frac{v}{\rho\sqrt{1+\varphi^2}}
\Bigl[-\frac{\sin\bigl(\rho(\bar z-\bar\gamma)\bigr)}{\rho}+\bar\gamma\cos\bigl(\rho(\bar z-\bar\gamma)\bigr)
\nonumber\\
&\qquad \qquad
+\bar z\,\psi_2(\rho\bar z,\gamma)
-\rho\bar\gamma\bar z\,\psi_1(\rho\bar z,\gamma)
-\frac{\varphi}{d}\Bigr],
\\
\dot\varphi
&=(1+\varphi^2)\omega
-\frac{v}{d}\varphi\sqrt{1+\varphi^2}.
\end{align}
\end{subequations}
where $\bar{z}$ is an auxiliary variable used for the backstepping design. Our backstepping design also exploits the following trigonometric identities
\begin{equation}
\cos(\arctan(s)) = \frac{1}{N(s)},
\quad
\sin(\arctan(s)) = \frac{s}{N(s)}, \label{eq:identities}
\end{equation}
where
\begin{equation}
N(s) = \sqrt{1+s^2}\,, \label{eq:N(s)}
\end{equation}
and hence \(N(s) \ge 1\) for all \(s \in \mathbb{R}\).
Then, we choose the backstepping coordinate
\begin{equation}
\boxed{\bar z=\bar\gamma+\frac{\arctan(k_2\rho\bar\delta)}{\rho},
\qquad k_2>1\,,}
\label{eq:backstepping_z}
\end{equation}
where
$\gamma=\rho\bar z-\arctan(k_2\rho\bar\delta)$.
The quotient in \eqref{eq:backstepping_z} is bounded in magnitude by
$k_2|\bar\delta|$ and has the smooth extension $k_2\bar\delta$ at $\rho=0$.
For brevity, we write $\psi_i(\rho \bar{z}, \gamma) = \psi_i$, $i=1,2$ and $N=N(k_2\rho\bar\delta)$ in the following.
The forward velocity is chosen as
\begin{equation}
\boxed{v=k_1\rho N\sqrt{1+\varphi^2},\qquad k_1>0.}
\label{eq:v_adaptive}
\end{equation}
 Considering \eqref{eq:identities}, \eqref{eq:backstepping_z} and \eqref{eq:v_adaptive}, system \eqref{eq:rewritten_normalized_polar_sordalen} becomes
\begin{subequations}
\label{eq:rewritten_normalized_polar_sordalen_3}
\begin{align}
\frac{\dot\rho}{k_1}
=&
- \rho
+ \rho^2 N(k_2 \rho \bar{\delta}) \psi_1(\rho \bar{z}, \gamma)  \bar{z},
\\[1mm]
\frac{\dot{\bar\delta}}{k_1}
=&
- (k_2-1)\bar{\delta}
+
 N(k_2 \rho \bar{\delta}) \left[\psi_2(\rho \bar{z},\gamma)
- \psi_1(\rho \bar{z},\gamma) \rho \bar{\delta} \right] \bar{z}
\\[2mm]
\frac{\dot{\bar z}}{k_1}
=&
 \left[ 1
-\rho  N(k_2 \rho \bar{\delta}) \psi_1(\rho\bar z,\gamma)\bar z \right]
 -\left(1 +
 \frac{k_2}{ N^2(k_2 \rho \bar{\delta})}\bar z
\right)
\nonumber \\[2mm]
&\times
\left(
k_2\bar\delta
- N(k_2 \rho \bar{\delta}) \psi_2(\rho\bar z,\gamma)\bar z
\right)
 -  N(k_2 \rho \bar{\delta}) \frac{\varphi}{d}\,,
\\[2mm]
\dot\varphi
={}&
(1+\varphi^2)\tilde\omega.
\end{align}
\end{subequations}
whose range-normalized states $(\rho,\bar{\delta},\bar{z},\varphi)$ evolve on $\mathcal{S}$. The motivation for the choice of \eqref{eq:v_adaptive} is that on the manifold $\bar z=0$, the first two normalized dynamics reduce to
$\dot\rho=-k_1\rho$ and
$\dot{\bar\delta}=-k_1(k_2-1)\bar\delta$, which also motivates
$k_2>1$.

\subsection{Exponential reparameterization of the unknown hitch length}
\label{sec:exponential_reparameterization}
Since $d>0$, introduce the unknown constant $b\in\mathbb R$ through
\begin{equation}
e^{-b}=\frac1d,\qquad e^b=d.
\label{eq:exponential_parameterization}
\end{equation}
Then, \eqref{eq:rewritten_normalized_polar_sordalen_3} is rewritten as
{
\allowdisplaybreaks
\begin{subequations}
\label{eq:adaptive_ready_dynamics}
\begin{align}
\frac{\dot\rho}{k_1}
&=-\rho+\rho^2N\psi_1\bar z,\label{eq:rho_dot}\\
\frac{\dot{\bar\delta}}{k_1}
&=-(k_2-1)\bar\delta
+N\bar z(\psi_2-\rho\bar\delta\psi_1),\label{eq:bar_delta_dot}\\
\frac{\dot{\bar z}}{k_1}
&=(1-\rho N\psi_1\bar z)\bar z-\left(1+\frac{k_2}{N^2}\right)
(k_2\bar\delta-N\psi_2\bar z)-e^{-b}N\varphi,
\label{eq:bar_z_dot}\\
\dot\varphi
&=(1+\varphi^2)
(\omega-e^{-b}k_1\rho N\varphi).
\label{eq:varphi_dot_adaptive}
\end{align}
\end{subequations}
}
Thus, the unknown parameter appears in both $\dot{\bar z}$ and
$\dot\varphi$. Let $\hat b\in\mathbb R$ denote its estimate and define
\begin{equation}
\tilde b=b-\hat b,\qquad \hat d=e^{\hat b}>0.
\label{eq:parameter_error}
\end{equation}
To cancel the uncertainty in \eqref{eq:varphi_dot_adaptive}, we introduce
\begin{equation}
\boxed{\omega=\frac{\tilde\omega}{1+\varphi^2}
+e^{-\hat b}k_1\rho N\varphi.}
\label{eq:omega_adaptive}
\end{equation}
where $\tilde\omega$ is an auxiliary angular input.
Multiplying the dynamics by $e^b$ and using
$e^b(e^{-\hat b}-e^{-b})=e^{\tilde b}-1$ gives
\begin{subequations}
\label{eq:adaptive_ready_dynamics2}
\begin{align}
\frac{e^b\dot\rho}{k_1}
&=e^b(-\rho+\rho^2N\psi_1\bar z),\\
\frac{e^b\dot{\bar\delta}}{k_1}
&=e^b\left[-(k_2-1)\bar\delta
+N\bar z(\psi_2-\rho\bar\delta\psi_1)\right],\\
\frac{e^b\dot{\bar z}}{k_1}
&=e^b(1-\rho N\psi_1\bar z)\bar z \nonumber \\ &\qquad -e^b\left(1+\frac{k_2}{N^2}\right)
(k_2\bar\delta-N\psi_2\bar z)-N\varphi,\\
e^b\dot\varphi
&=e^b\tilde\omega
+(e^{\tilde b}-1)(1+\varphi^2)k_1\rho N\varphi.
\end{align}
\end{subequations}
\subsection{Estimate for the virtual steering design
}
\begin{lemma}
\label{lem:adaptive_quadratic_estimate}
Let
\begin{equation}
V_1=\frac{e^b}{2}
\left(\rho^2+\bar\delta^2+\bar z^2\right)\,. \label{eq:V1}
\end{equation}
Its time derivative along
\eqref{eq:adaptive_ready_dynamics2} satisfies
\begin{equation}
\begin{aligned}
\frac{\dot V_1}{k_1}
\leq{}&
-\frac{e^b}{2}\rho^2
-\frac{e^b(k_2-1)}{2}\bar\delta^2
+e^b\alpha\bar z
-N\bar z\varphi,
\end{aligned}
\label{eq:V1_before_adaptation}
\end{equation}
where
\begin{equation}
\begin{aligned}
\alpha(\rho,\bar\delta,\bar z)
=
\left[
1+N^2
\frac{2K+(\rho^2+\bar\delta^2+\bar z^2)^2}{2}
\right]\bar z,
\end{aligned}
\label{eq:alpha_adaptive}
\end{equation}
and
\begin{equation}
K=1+k_2+\frac{(1+k_2+k_2^2)^2}{2(k_2-1)}.
\label{eq:K_constant}
\end{equation}
\end{lemma}

\begin{proof}
The time derivative of \eqref{eq:V1} along the trajectories of \eqref{eq:adaptive_ready_dynamics2} is
\begin{equation}
\frac{\dot V_1}{k_1}
=e^b\left[
-\rho^2-(k_2-1)\bar\delta^2+\bar z^2+T_1+T_2
\right]-N\bar z\varphi,
\label{eq:V1_exact_adaptive}
\end{equation}
where
\begin{align}
T_1
&=N
\psi_1\rho\bar z
(\rho^2-\bar\delta^2-\bar z^2),
\nonumber\\
T_2
&=N
\psi_2\bar\delta\bar z+
\left(
N
+\frac{k_2}{N}
\right)
\psi_2\bar z^2-
\left(
k_2+\frac{k_2^2}{N^2}
\right)\bar\delta\bar z.
\nonumber
\end{align}
Since $|\psi_i(\rho\bar z,\gamma)|\leq1$ for $i=1,2$,
$N(k_2\rho\bar\delta)\geq1$, and $k_2>1$, two applications
of Young's inequality yield
\begin{align}
T_1
&\leq
|\rho|N(k_2\rho\bar\delta)|\bar z|
(\rho^2+\bar\delta^2+\bar z^2)
\nonumber\\
&\leq
\frac{\rho^2}{2}
+\frac{N^2(k_2\rho\bar\delta)\bar z^2}{2}
(\rho^2+\bar\delta^2+\bar z^2)^2, \label{eq:adaptive_young_bounds1}
\\
T_2
&\leq
(1+k_2+k_2^2)N(k_2\rho\bar\delta)
|\bar\delta\bar z|
+
(1+k_2)N^2(k_2\rho\bar\delta)\bar z^2
\nonumber\\
&\leq
\frac{k_2-1}{2}\bar\delta^2
+KN^2(k_2\rho\bar\delta)\bar z^2.
\label{eq:adaptive_young_bounds2}
\end{align}
Substitute \eqref{eq:adaptive_young_bounds1} and \eqref{eq:adaptive_young_bounds2} into
\eqref{eq:V1_exact_adaptive}, using
\eqref{eq:alpha_adaptive} proves
\eqref{eq:V1_before_adaptation}.
\end{proof}

\section{Adaptive Backstepping for the Tractor-Trailer with Unknown Hitch Length}
\label{sec:adaptive_backstepping}

\subsection{Virtual steering and the adaptive error coordinate}

To obtain a $\bar z$-damping term in
\eqref{eq:V1_before_adaptation}, first consider the ideal virtual input
$\varphi=e^b\varphi^*(\rho,\bar\delta,\bar z)$, where
\begin{equation}
\boxed{
\varphi^*(\rho,\bar\delta,\bar z)
=k_3\bar z+\alpha(\rho,\bar\delta,\bar z),
\qquad k_3>0\,,}
\label{eq:virtual_input_varphi}
\end{equation}
where $\alpha$ is given in \eqref{eq:alpha_adaptive}.
Then, the indefinite term $e^b \alpha \bar{z} - N \bar{z} \varphi$ in \eqref{eq:V1_before_adaptation} with
$\alpha(\rho,\bar\delta,\bar z)\bar z\geq0$, \eqref{eq:virtual_input_varphi} and
$N(k_2\rho\bar\delta)\geq1$ becomes
\begin{equation}
\begin{aligned}[b]
&e^b\left[\alpha(\rho,\bar\delta,\bar z)\bar z
-N(k_2\rho\bar\delta)\bar z
\varphi^*(\rho,\bar\delta,\bar z) \right]
\\
&=-e^b \left[k_3N\bar z^2
+\bigl[N-1\bigr]
\alpha(\rho,\bar\delta,\bar z)\bar z \right]
\leq-e^b k_3\bar z^2.
\end{aligned}
\label{eq:virtual_steering_dissipation}
\end{equation}
Now, let the adaptive steering error be
\begin{equation}
\boxed{
\eta=\varphi-e^{\hat b}\varphi^*(\rho,\bar\delta,\bar z)\,.}
\label{eq:adaptive_backstepping_error}
\end{equation}
Since \eqref{eq:parameter_error} gives
$e^b-e^{\hat b}=e^{\hat b}(e^{\tilde b}-1)$,
rearranging \eqref{eq:adaptive_backstepping_error}
expresses the error relative to the ideal target as
\begin{equation}
\begin{aligned}
\varphi-e^b\varphi^*(\rho,\bar\delta,\bar z)
=\eta-e^{\hat b}(e^{\tilde b}-1)
\varphi^*(\rho,\bar\delta,\bar z).
\end{aligned}
\label{eq:adaptive_virtual_decomposition}
\end{equation}
Substituting \eqref{eq:adaptive_virtual_decomposition} into
\eqref{eq:V1_before_adaptation} and applying
\eqref{eq:virtual_steering_dissipation} yields
\begin{align}
\frac{\dot V_1}{k_1}
\leq{}&-e^b\left[
\frac{\rho^2}{2}
+\frac{k_2-1}{2}\bar\delta^2
+k_3\bar z^2
\right]
\nonumber\\
&-N\bar z\eta
+(e^{\tilde b}-1)e^{\hat b}N
\bar z\varphi^*(\rho,\bar\delta,\bar z).
\label{eq:V1_adaptive_error_bound}
\end{align}

\begin{figure*}[t!]
\begin{equation}
\hspace*{-0.3cm}
\begin{aligned}
&\dot V \leq{}
-e^b\left[\frac{\rho^2}{2}
+\frac{k_2-1}{2}\bar\delta^2+k_3\bar z^2\right]
-k_4\eta^2
+e^b\eta\Biggl[
\tilde\omega -e^{\hat b}\Biggl\{
\varphi_\rho^*\dot\rho
+\varphi_{\bar\delta}^*\dot{\bar\delta}  +k_1\varphi_{\bar z}^*
\Biggl(
\left[1-\rho N\psi_1 \bar z\right]\bar z
-\left(1+\frac{k_2}{N^2}\right)
\left[k_2\bar\delta-N\psi_2 \bar z\right] \\ &-e^{-\hat b}N\varphi
\Biggr)
\Biggr\}
-e^{\hat b}\varphi^*\dot{\hat b}
-e^{-\hat b}(N\bar z-k_4\eta)
\Biggr]
+(e^{\tilde b}-1)\Biggl[
e^{\hat b}N\bar z\varphi^*
+\eta\left\{
N\bar z-k_4\eta
+k_1N\varphi\left[\rho(1+\varphi^2)
-e^{\hat b}\varphi_{\bar z}^*\right]
\right\}
-\frac{\dot{\hat b}}{\Gamma}
\Biggr]
\label{eq:adaptive_lyapunov_before_update}
\end{aligned}
\end{equation}
\hrulefill
\end{figure*}

\subsection{Derivation of steering and parameter update}
Consider %
\begin{equation}
V=\frac{V_1}{k_1}+\frac{e^b}{2}\eta^2
+\frac{e^{\tilde b}-\tilde b-1}{\Gamma},
\qquad \Gamma>0.
\label{eq:adaptive_lyapunov}
\end{equation}
Since $\dot{\tilde b}=-\dot{\hat b}$, its derivative is
\begin{equation}
\dot V=\frac{\dot V_1}{k_1}+e^b\eta\dot\eta
-\frac{e^{\tilde b}-1}{\Gamma}\dot{\hat b}.
\label{eq:adaptive_lyapunov_initial_derivative}
\end{equation}
To express \eqref{eq:adaptive_lyapunov_initial_derivative}
in terms of the steering $\tilde \omega$, differentiating
\eqref{eq:adaptive_backstepping_error} using
\eqref{eq:adaptive_ready_dynamics2} gives
\begin{equation}
e^b\dot\eta
=e^b\left[\tilde\omega-e^{\hat b}\frac{d\varphi^*}{dt}
-e^{\hat b}\varphi^*\dot{\hat b}\right]
+(e^{\tilde b}-1)k_1\rho N(1+\varphi^2)\varphi,
\label{eq:eta_before_feedback}
\end{equation}
where
\begin{equation}
\frac{d\varphi^*}{dt}
=\varphi_\rho^*\dot\rho
+\varphi_{\bar\delta}^*\dot{\bar\delta}
+\varphi_{\bar z}^*\dot{\bar z}\,,
\label{eq:known_virtual_derivative}
\end{equation}
and partial derivatives are given in
\eqref{eq:partial_rho}---\eqref{eq:partial_z} in the Appendix.
Substituting \eqref{eq:eta_before_feedback}, \eqref{eq:known_virtual_derivative}
and \eqref{eq:bar_z_dot} into \eqref{eq:adaptive_lyapunov_initial_derivative},
applying \eqref{eq:V1_adaptive_error_bound}, using
$e^{b-\hat b}=e^{\tilde b}$, and adding and subtracting
$k_4\eta^2$ with $k_4>0$ gives
\eqref{eq:adaptive_lyapunov_before_update}.
Both brackets in \eqref{eq:adaptive_lyapunov_before_update}
can be canceled without knowing $b$.
Set
{\allowdisplaybreaks
\begin{align}
\tilde\omega={}&
e^{\hat b}\Biggl\{
\varphi_\rho^*\dot\rho
+\varphi_{\bar\delta}^*\dot{\bar\delta}
+k_1\varphi_{\bar z}^*
\Biggl(
\left[1-\rho N\psi_1(\rho\bar z,\gamma)\bar z\right]\bar z \nonumber
\\ &\quad -\left(1+\frac{k_2}{N^2}\right)
\left[k_2\bar\delta-N\psi_2(\rho\bar z,\gamma)\bar z\right]
-e^{-\hat b}N\varphi
\Biggr)
\Biggr\} \nonumber \\
&\qquad +e^{\hat b}\varphi^*\dot{\hat b}
+e^{-\hat b}(N\bar z-k_4\eta)\,,
\label{eq:tilde_omega_adaptive}
\end{align}
}
where $\dot\rho$ and $\dot{\bar\delta}$ are defined in
\eqref{eq:rho_dot} and \eqref{eq:bar_delta_dot}.
Then set the bracket multiplying $e^{\tilde b}-1$ in \eqref{eq:adaptive_lyapunov_before_update} to zero
by choosing
\begin{equation}
\hspace*{-0.3cm}
\begin{aligned}[b]
 \dot{\hat b}
&=\Gamma\Big[
e^{\hat b}N\bar z\varphi^*
 \\ &\qquad +\eta\left\{
N\bar z-k_4\eta
+k_1N\varphi\left[\rho(1+\varphi^2)
-e^{\hat b}\varphi_{\bar z}^*\right]
\right\}
\Big].
\end{aligned}
\label{eq:adaptive_update}
\end{equation}
Substituting \eqref{eq:tilde_omega_adaptive} and \eqref{eq:adaptive_update} in \eqref{eq:adaptive_lyapunov_before_update} yields
\begin{equation}
\dot V\leq
-\frac{e^b}{2}\rho^2
-\frac{e^b(k_2-1)}{2}\bar\delta^2
-e^bk_3\bar z^2-k_4\eta^2
\leq0.
\label{eq:adaptive_dissipation}
\end{equation}

\section{Stability Analysis}
\label{sec:stability_analysis}

\begin{theorem}
\label{thm:adaptive_parking}
Consider the system \eqref{eq:good_for_backstepping} with an
arbitrary unknown $d>0$, under the feedback laws
\eqref{eq:v_adaptive}, \eqref{eq:omega_adaptive}, and
\eqref{eq:tilde_omega_adaptive}, together with the update law
\eqref{eq:adaptive_update}, where $k_1,k_3,k_4,\Gamma>0$
and $k_2>1$. For every initial condition
$(\rho(0),\bar\delta(0),\bar\gamma(0),\varphi(0))
\in \mathcal{S}$ and every
$\hat b(0)\in\mathbb R$, for all $t\ge 0$, it holds that
\begin{equation}
\lim_{t\to\infty}
(\rho(t),\bar\delta(t),\bar\gamma(t),\varphi(t))
=(0,0,0,0).
\label{eq:adaptive_normalized_polar_convergence}
\end{equation}
Furthermore, the estimate $\hat b(t)$ remains bounded for all $t \ge 0$.
\end{theorem}

\begin{proof}
By \eqref{eq:adaptive_dissipation}, the Lyapunov function
\eqref{eq:adaptive_lyapunov} satisfies $V(t)\leq V(0)$. Hence,  $(\rho, \bar \delta, \bar z, \hat b )$ remain bounded for all $t \ge 0$. The convergence \eqref{eq:adaptive_normalized_polar_convergence} follows from LaSalle's theorem.
\end{proof}

\section{Simulation Results}
\begin{figure}
\centering
\includegraphics[width=\linewidth]{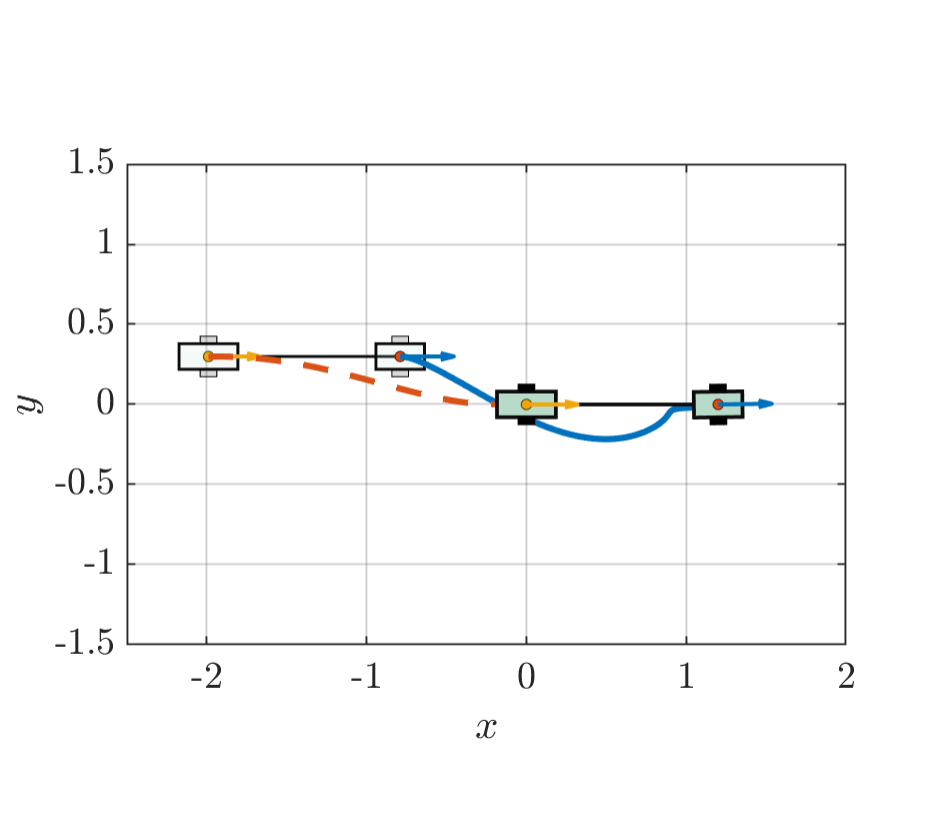}
\caption{Tractor and trailer parking trajectories.
Vehicle outlines and arrows indicate the initial and final
configurations and headings.}
\label{fig:adaptive_cartesian_trajectories}
\end{figure}

\begin{figure}
\centering
\includegraphics[width=\linewidth]{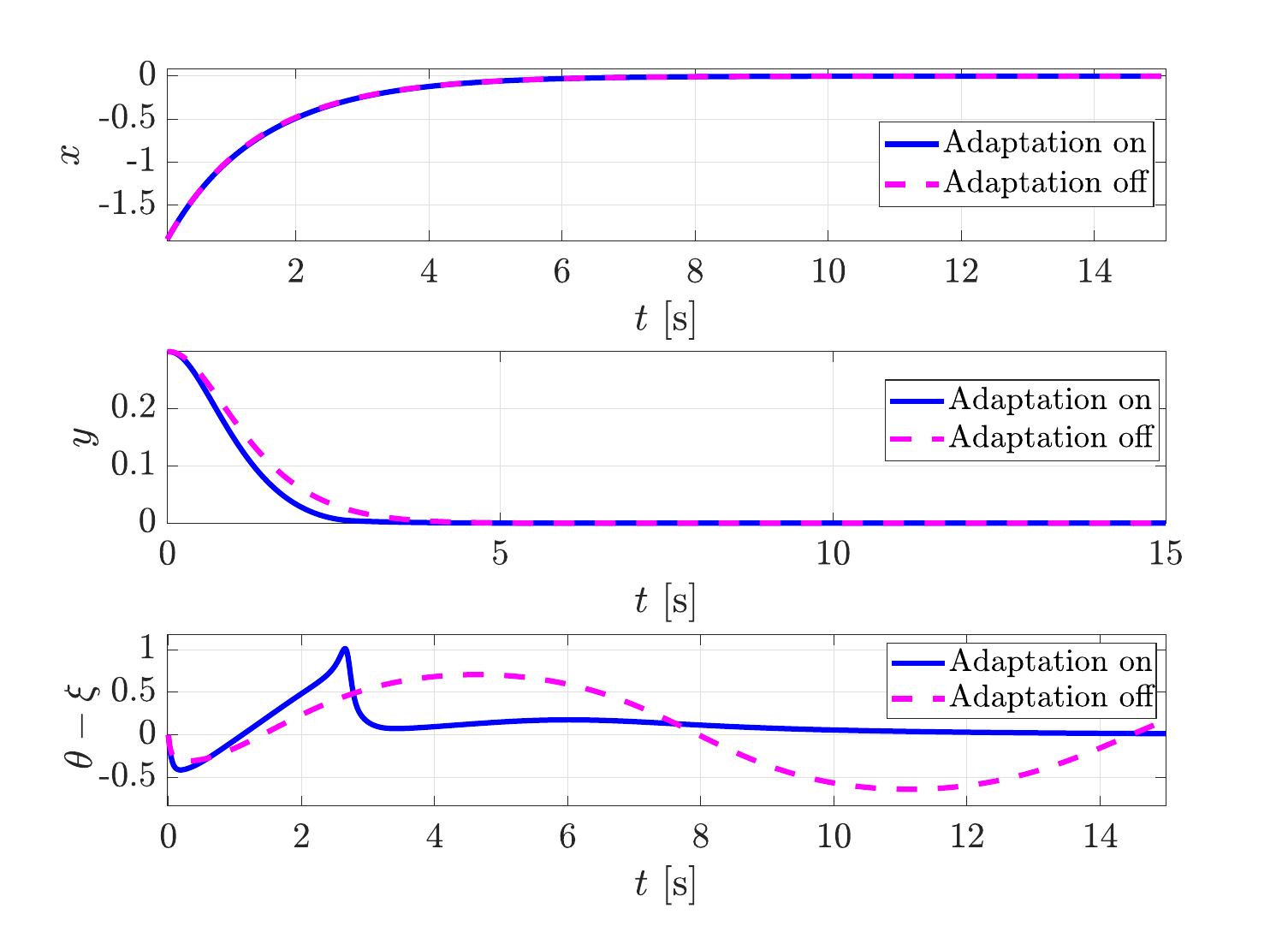}
\caption{Tractor position and relative heading with adaptation
on (solid blue) and off (dashed magenta).}
\label{fig:adaptive_state_comparison}
\end{figure}

\begin{figure}
\centering
\includegraphics[width=\linewidth,trim={0 6cm 0 0},clip]
{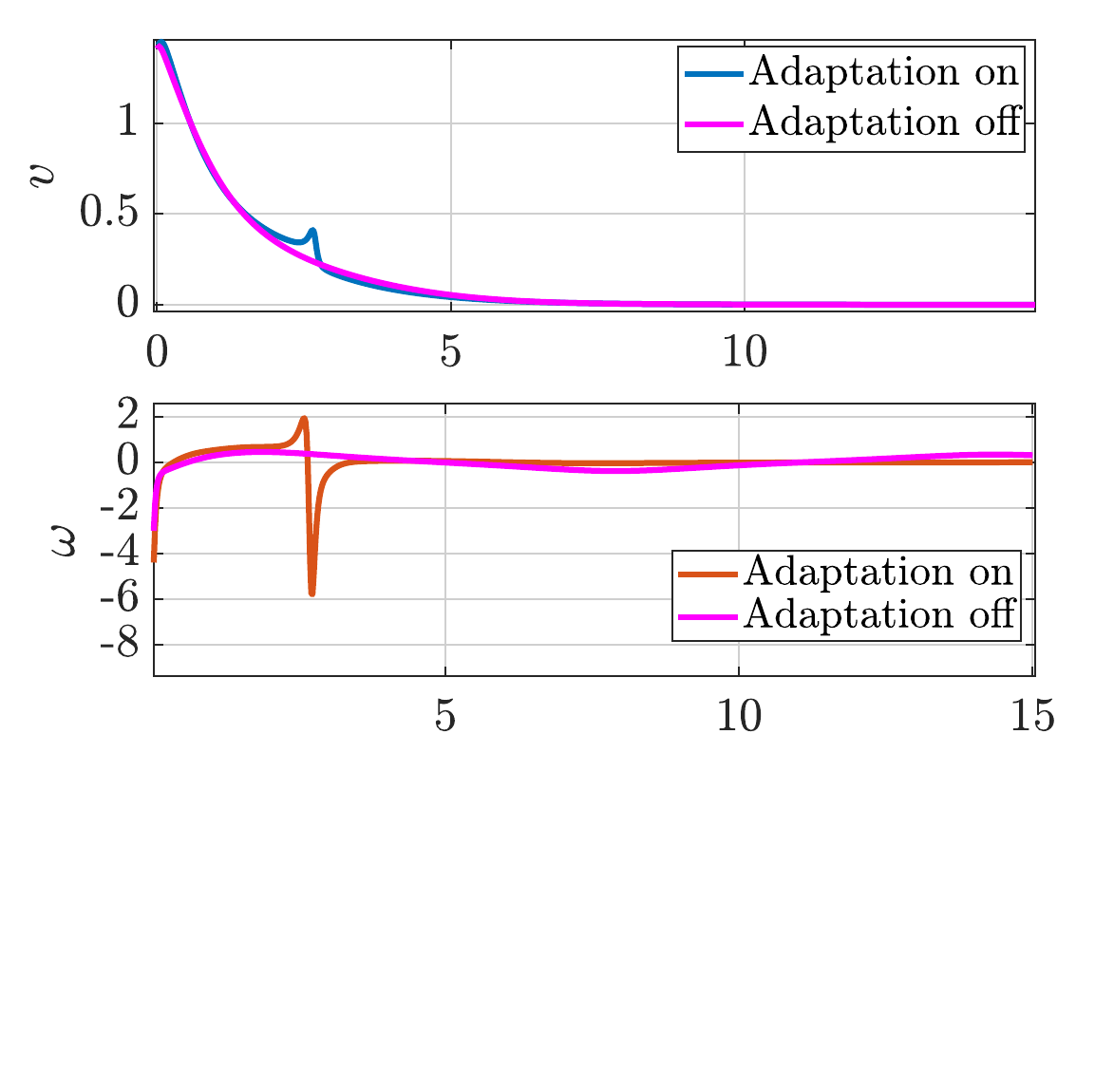}
\caption{Control inputs $v$ and $\omega$ with adaptation
on (solid blue) and off (dashed magenta).}
\label{fig:adaptive_inputs}
\end{figure}

\begin{figure}
\centering
\includegraphics[width=\linewidth]{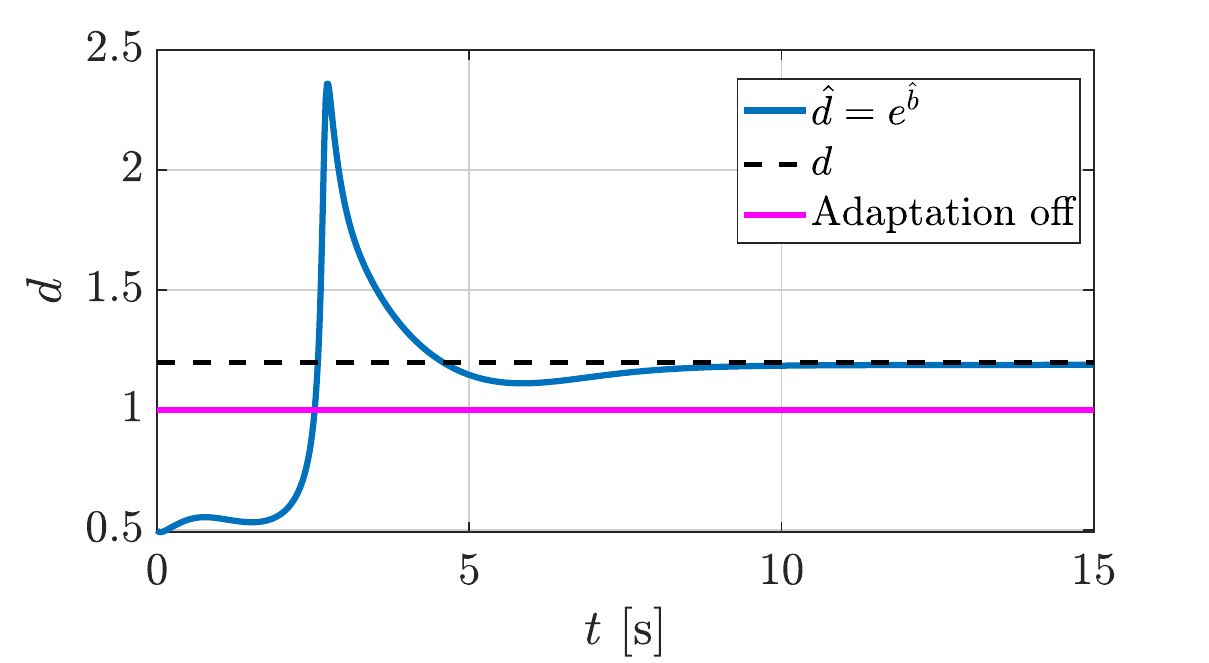}
\caption{Hitch-length estimate $\hat d=e^{\hat b}$ with
adaptation on (solid blue) and off (dashed magenta).
The dashed black line marks the true length $d=1.2$.}
\label{fig:adaptive_length_estimate}
\end{figure}

Figures~\ref{fig:adaptive_cartesian_trajectories}--\ref{fig:adaptive_length_estimate}
show a forward parking maneuver of
\eqref{eq:sordalen_tractor_trailer} under
\eqref{eq:v_adaptive}, \eqref{eq:omega_adaptive}, and
\eqref{eq:tilde_omega_adaptive}.
The initial configuration is
$(x_0,y_0,\theta_0,\xi_0)=(-2\cos(0.1),3\sin(0.1),0,0)$,
and the target is $(x^*,y^*,\theta^*,\xi^*)=(0,0,0,0)$.
The true hitch length is $d=1.2$, which is not supplied to
the controller.

With adaptation enabled, we use $k_4=1.25$, $\Gamma=0.05$
in \eqref{eq:adaptive_update}, and $\hat b(0)=\ln(0.5)$.
With adaptation disabled, we use $k_4=0.25$, $\Gamma=0$,
and $\hat b(0)=0$, so that $\hat d(t)\equiv1$.
The latter recovers the nonadaptive controller in
\cite{todorovski2027global} with nominal
hitch length $\hat d=1$ and gain rescaling
$k_{4,\mathrm{NA}}=k_4/\hat d=0.25$.
The two runs therefore use different steering gains and
initial estimates from the same physical configuration.

Fig.~\ref{fig:adaptive_state_comparison} shows similar
longitudinal trailer motion, with the lateral position
approaching zero in both cases. The  relative
heading $\theta - \xi$ of the adaptive controller settles near zero after an initial transient,
whereas in the nonadaptive case retains substantial
oscillations over the simulated interval.
The control inputs are compared in Fig.~\ref{fig:adaptive_inputs}.
The adaptive estimate in Fig.~\ref{fig:adaptive_length_estimate}
remains positive and reaches approximately $1.19$ at
$t=15\,\mathrm{s}$, close to the true hitch length.
This is consistent with Theorem~\ref{thm:adaptive_parking},
which does not require exact parameter identification.

\section{Conclusion}
The present design achieves parking without prior
knowledge of the hitch length or exact parameter identification.
It establishes asymptotic convergence using the trailer's position,
while our known-length companion design~\cite{todorovski2027global}
provides exponential convergence guarantees and can be implemented
using the tractor's position.
The design combines range-normalized polar coordinates with an
exponential parameterization that preserves positivity of the
length estimate without requiring known bounds on the true length.
The Lyapunov analysis establishes convergence of the normalized
parking errors, boundedness of the parameter estimate, and
avoidance of jackknifing for every admissible initial configuration.

\section*{Appendix}
\begin{remark}[Derivative of the virtual steering law]
We denote
$\varphi_\rho^*=\partial\varphi^*/\partial\rho$,
$\varphi_{\bar\delta}^*=\partial\varphi^*/\partial\bar\delta$,
and
$\varphi_{\bar z}^*=\partial\varphi^*/\partial\bar z$
for the partial derivatives in \eqref{eq:known_virtual_derivative}.
Differentiating \eqref{eq:virtual_input_varphi} using
\eqref{eq:alpha_adaptive} gives
\begin{align}
\varphi_\rho^*
&=\rho\bar z
\left[
k_2^2\bar\delta^2
\left(2K+(\rho^2+\bar\delta^2+\bar z^2)^2\right)
+2N^2(\rho^2+\bar\delta^2+\bar z^2)
\right],
\label{eq:partial_rho}\\
\varphi_{\bar\delta}^*
&=\bar\delta\bar z
\left[
k_2^2\rho^2
\left(2K+(\rho^2+\bar\delta^2+\bar z^2)^2\right)
+2N^2(\rho^2+\bar\delta^2+\bar z^2)
\right],
\label{eq:partial_delta}\\
\varphi_{\bar z}^*
&=1+k_3+\frac{N^2}{2}
\left[
2K+(\rho^2+\bar\delta^2+\bar z^2)
(\rho^2+\bar\delta^2+5\bar z^2)
\right].
\label{eq:partial_z}
\end{align}
\end{remark}

\input{tractor_trailer_adaptive_blue.bbl}

\end{document}

%% file: adaptive_geometry.tex
\resizebox{0.98\linewidth}{!}{%
\begin{tikzpicture}[
    >=Stealth,
    draw=black,
    text=black,
    line width=.65pt,
    pics/trailer/.style={code={
        \draw[fill=white]
            (-.48,-.24) rectangle (.48,.24);
        \draw[line width=1.2pt]
            (0,-.275)--(0,.275);
        \draw[line width=2.5pt]
            (-.10,-.275)--(.10,-.275);
        \draw[line width=2.5pt]
            (-.10,.275)--(.10,.275);
    }},
    pics/tractor/.style={code={
        \draw[fill=white]
            (-.32,-.27) rectangle (.32,.27);
        \draw[line width=1.2pt]
            (0,-.305)--(0,.305);
        \draw[line width=2.5pt]
            (-.11,-.305)--(.11,-.305);
        \draw[line width=2.5pt]
            (-.11,.305)--(.11,.305);
    }}
]

\coordinate (T) at (-3.5,-2.1);
\coordinate (U) at ($(T)+(-25:1.85)$);
\coordinate (O) at (0,0);
\coordinate (Ud) at (1.85,0);

\draw[->] (-4.15,0)--(3.05,0);
\draw[->] (0,-3.55)--(0,.65);

\begin{scope}[draw=black!30,text=black!30]
    \pic at (O) {trailer};
    \pic at (Ud) {tractor};

    \draw[line width=1pt] (O)--(Ud);
    \draw[->] (O)--($(O)+(1.12,0)$);
    \draw[->] (Ud)--($(Ud)+(1.00,0)$);

    \fill[black!30] (O) circle(1.5pt);
    \fill[black!30] (Ud) circle(1.5pt);
\end{scope}

\pic[rotate=-25] at (T) {trailer};
\pic[rotate=35] at (U) {tractor};

\draw[densely dotted]
    (T)--(T |- O) node[above] {$x$};
\draw[densely dotted]
    (T)--(O |- T) node[right] {$y$};

\draw[line width=1pt]
    (T)--(U) node[midway,below=5pt] {$d$};

\draw[->] (T)--($(T)+(-25:1.12)$);
\draw[->] (U)--($(U)+(35:1.00)$);

\fill (T) circle(1.5pt);
\fill (U) circle(1.5pt);

\draw[dashed]
    (T)--(O) node[pos=.74,above left] {$\rho$};

\fill (O) circle(1.6pt);
\node[above left=9pt] at (O) {$0$};

\draw[densely dotted]
    (U)--($(U)+(1.08,0)$);

\draw[->]
    ($(T)+(1.90,0)$)
    arc[start angle=0,end angle=30.9638,radius=1.90];
\node[inner sep=1pt]
    at ($(T)+(18:2.10)$) {$\delta$};

\draw[->]
    ($(T)+(.80,0)$)
    arc[start angle=0,end angle=-25,radius=.80];
\node[inner sep=1pt]
    at ($(T)+(-12.5:1.03)$) {$\xi$};

\draw[->]
    ($(T)+(-25:1.32)$)
    arc[start angle=-25,end angle=30.9638,radius=1.32];
\node[inner sep=1pt]
    at ($(T)+(12:1.53)$) {$\gamma$};

\draw[->]
    ($(U)+(.73,0)$)
    arc[start angle=0,end angle=35,radius=.73];
\node[inner sep=1pt]
    at ($(U)+(20:1.00)$) {$\theta$};

\end{tikzpicture}%
}